\documentclass[preprint,12pt, a4paper]{elsarticle}

\usepackage{amssymb}
\usepackage{amsmath}
\usepackage{caption}
\usepackage{subcaption}
\usepackage{tikz}
\usepackage{blkarray}
\usepackage{url}
\usepackage{algorithmic}
\usepackage{algorithm}
\usepackage{float}
\usepackage{hyperref}
\usepackage{makecell}
\usepackage{booktabs}

\restylefloat{table}

\usepackage[utf8]{inputenc}

\begin{document}

\begin{frontmatter}

\title{A computational framework for automated recurrence plot construction and analysis}

\author[1]{Piotr Sionkowski}
\author[1]{Dariusz Pojda}
\author[1]{Krzysztof Domino\corref{cor1}}

\ead{ kdomino@iitis.pl }

\cortext[cor1]{Corresponding author}

\address[1]{Institute of Theoretical and Applied Informatics, Polish Academy of Sciences, Ba{\l}tycka 5, 44-100 Gliwice, Poland}

\begin{abstract}
Time series analysis is widely used across scientific and engineering disciplines to characterize the behavior of complex dynamical systems. The recurrence-plot package provides a Python framework for nonlinear time series analysis based on recurrence plots, a physics-inspired methodology originating from the theory of dynamical systems and chaos. Existing software primarily focuses on classical recurrence quantification analysis (RQA) and typically requires manual selection of key parameters governing phase-space reconstruction and recurrence plot construction, limiting reproducibility and scalability.

The proposed package addresses these limitations by introducing automated workflows for recurrence plot generation and analysis with minimal user intervention. It implements automated methods for estimating the embedding parameters and provides a scaling-based approach to the assessment of recurrence thresholds, improving the reproducibility and consistency of recurrence analysis. Beyond standard RQA measures, the package includes tools for outlier detection, analysis of fractal and recurrence structures, and scaling-based characterization of nonlinear dynamics. Recurrence plots can also be treated as image representations of time series, enabling integration with computer vision and machine learning techniques.

Designed as a modular and user-friendly library, the package is demonstrated on representative datasets from climate science and finance, as well as artificial data. By combining automated parameter estimation with advanced recurrence analysis, recurrence-plot extends the functionality of existing software and provides an accessible platform for analyzing nonlinear dynamical systems.
\end{abstract}


\end{frontmatter}


\section{Introduction}

Time series analysis is a key area of data engineering, with extensive literature covering clustering, classification, segmentation, prediction, and anomaly detection~\cite{esling2012time}. However, these general-purpose methods are typically not tailored to the underlying dynamics of the data-generating systems (physical, climatic, medical, social, or financial). This limitation motivates the development of physics-inspired approaches. In this work, we focus on the recurrence plot (RP) methodology, grounded in the premise that RPs capture most of the essential information about complex dynamical systems~\cite{thiel2004much}. RPs have been successfully applied across diverse domains~\cite{marwan2008historical}, including biomedical signal analysis~\cite{huang2023eeg}, climate studies~\cite{okoniewska2025scalable}, and financial data analysis~\cite{krishnadas2022recurrence}.

The construction of a recurrence plot requires several parameters that strongly influence the resulting representation. First, the phase space of the dynamical system is reconstructed from the observed time series using delay-coordinate embedding, which requires selecting the embedding dimension $d$ and the time delay $\tau$ according to Takens' embedding theorem~\cite{takens1981detecting}. The embedding dimension should be sufficiently large to unfold the system dynamics without introducing self-intersections, whereas the time delay should ensure that consecutive embedding coordinates contain complementary rather than redundant information. In practice, these parameters are commonly estimated using methods such as false nearest neighbors (FNN) for $d$~\cite{kennel1992determining} and average mutual information (AMI) for $\tau$~\cite{fraser1986independent}. Once the embedded trajectories have been reconstructed, a recurrence threshold $\Lambda$ (often denoted by $\varepsilon$ in the literature) is used to determine whether two states are considered recurrent based on the distance between their phase-space vectors. The choice of $\Lambda$ directly affects the density and topology of the recurrence plot and, consequently, the values of recurrence quantification analysis (RQA) measures. Appropriate and preferably automated selection of these parameters is therefore essential for obtaining reliable and reproducible recurrence analyses.
Recent work has also explored neural network--based approaches to RPs, offering powerful data-driven representations, particularly in biomedical applications~\cite{huang2023eeg}. From a theoretical perspective, RPs exhibit properties characteristic of complex systems, including power-law scaling behavior (see Section 3.6 in~\cite{marwan2007recurrence}). 

A variety of software tools implementing RP construction, recurrence quantification analysis (RQA), and recurrence-network analysis are currently available. The Python package \emph{PyRQA} provides high-performance, GPU-accelerated implementations of classical RQA measures~\cite{rawald2017pyrqa,marwan2002recurrence}. The MATLAB \emph{Cross Recurrence Plot Toolbox (CRP Toolbox)} extends these capabilities by integrating recurrence-network measures, such as clustering coefficient and transitivity, interpreting the recurrence matrix as a complex network adjacency matrix~\cite{marwan2009complex}. Similar functionality is available in the R package \emph{crqa}~\cite{coco2021crqa} and the Julia package \emph{RecurrenceAnalysis.jl}~\cite{recurrenceanalysisjl}, both offering parameter estimation routines. In the \emph{RecurrenceAnalysis.jl} case the package is integrated with \emph{DynamicalSystems.jl} \url{https://github.com/JuliaDynamics/DynamicalSystems.jl} offering the advanced automated selection of the recurrence plots parameters $\tau$ and $d$. Additionally, the Python package \emph{pyunicorn} integrates recurrence-network analysis into a broader complex-network framework~\cite{donges2015pyunicorn}. 

Despite this rich software ecosystem, existing tools do not fully address the need for automated and integrated recurrence analysis workflows. In particular, the availability of automated procedures for estimating embedding parameters ($\tau$ and $d$), assessing recurrence thresholds ($\Lambda$), and detecting more complex recurrence structures varies across existing packages. To address these limitations, we build upon the systematic time series pre-processing framework and methodological components introduced in~\cite{weber2022statistical} and extend them within the \emph{recurrence-plot.py} package.

The contribution of the present work lies not only in integrating existing methods into a unified Python framework, but also in extending the pattern-detection capabilities. In particular, we generalize the detection of dark square regions to rectangular regions with independently varying dimensions, allowing the identification of patterns with different temporal extents. Furthermore, the proposed procedure supports the detection of multiple such regions within a recurrence plot. These extensions, together with the integration of parameter estimation, recurrence analysis, and visualization tools, provide a more comprehensive framework for investigating structures in time series. In addition, the package provides random-walk-based visualization tools for exploring recurrence structures and supports their characterization using the Hurst exponent. This provides a complementary perspective on the detected patterns, extending the analysis beyond geometric properties of recurrence plots toward the characterization of their statistical properties. The potential usefulness of this approach is illustrated through an application to meteorological time series.

\begin{table*}[t]
\centering
\scriptsize
\caption{Comparison of selected software packages for recurrence analysis. 
RP: recurrence plot construction; RQA: recurrence quantification analysis; Recurrence Measures: advanced metrics beyond standard RQA (e.g., complex network characteristics). $\checkmark$: fully supported; $\times$: not supported; Partial: semi-automatic support or limited functionality.}
\label{tab:comparison}

\begin{tabular}{llccccccc}
\toprule
Software &
Lang. &
RP &
\shortstack{Auto\\$\tau$} &
\shortstack{Auto\\$d$} &
\shortstack{Threshold\\selection} &
RQA &
\shortstack{Recurrence\\Measures} &
GPU \\
\midrule

PyRQA & Python & $\checkmark$ & $\times$ & $\times$ & Manual & $\checkmark$ & $\times$ & $\checkmark$ \\
CRP Toolbox & MATLAB & $\checkmark$ & Partial & Partial & Manual & $\checkmark$ & $\checkmark$ & $\times$ \\
crqa & R & $\checkmark$ & Partial & Partial & Partial & $\checkmark$ & $\times$ & $\times$ \\
RecurrenceAnalysis & Julia & $\checkmark$ & $\checkmark$ & $\checkmark$ & Partial & $\checkmark$ & $\checkmark$ & $\times$ \\
pyunicorn & Python & $\checkmark$ & $\times$ & $\times$ & Manual & Partial & $\checkmark$ & $\times$ \\
\textbf{recurrence-plot (Ours)} & Python & $\checkmark$ & $\checkmark$ & $\checkmark$ & Scaling-based & $\checkmark$ & $\checkmark$ & $\times$ \\
\bottomrule
\end{tabular}
\end{table*}

The remainder of this paper is organized as follows: in Section~\ref{sec::methodology} we present the methodology of automated recurrence plot parameter determination and recurrence measures, in Section~\ref{sec::implementation} we discuss the implementation of the methodology, in Section~\ref{sec::validation} we present a simulation study and validation on artificial and real data, in Section~\ref{sec::performance} we analyze the computational performance, while in Section~\ref{sec::impact} we present discussion and conclusions.

\section{Methodology}\label{sec::methodology}

\subsection{Recurrence plot construction}

Our software leverages recurrence plots to analyze large datasets of univariate time series, represented as
\begin{equation}
\vec{x} = (x_1, x_2, \ldots, x_N).
\label{eq::series}
\end{equation}
In the pre-processing stage, the original time series is embedded into a sequence of delayed vectors. Specifically, it is transformed into $\mathcal{N} = (N - \tau (d-1))$ sub-series indexed by $i$:
\begin{equation}
\vec{y}_{i}^{(d, \tau)} = \left(x_{i}, x_{i+\tau}, x_{i+2 \tau}, \ldots, x_{i+(d-1) \tau} \right),
\label{vector}
\end{equation}
where each vector is assumed to capture relevant dynamical information about the system.

The recurrence matrix $M$~\cite{thiel2004much} is then defined element-wise as:
\begin{equation}
m_{i, i'}(\Lambda) =
\begin{cases}
0 & \text{if } | \vec{y}_i^{(d, \tau)} - \vec{y}_{i'}^{(d, \tau)} |^2 \leq \Lambda, \\
1 & \text{otherwise,}
\end{cases}
\label{eq::m_matrix}
\end{equation}
for $i, i' \in \{1, 2, \ldots, \mathcal{N} \}$. The matrix is parameterized by the recurrence threshold $\Lambda$~\cite{YANG2015361}. 

This definition yields a binary, symmetric matrix that can be visualized as a recurrence plot, where white pixels correspond to recurrences ($m_{i,i'} = 0$) and black pixels otherwise. (To be precise, we use an inverted recurrence matrix to be more intuitive and illustrative for automated methods of recurrence plot analysis: nearby states receive $0$, while distant states receive $1$; however, the generalization is straightforward.) The main diagonal consists entirely of recurrences and thus forms a trivial symmetry axis. Beyond this basic structure, recurrence plots encode rich dynamical information that can be quantified using various measures. For instance, the recurrence rate ($RR$) is defined as the fraction of recurrent points (zeros) in Eq.~\eqref{eq::m_matrix}. 

To support both the construction and evaluation of recurrence plots, we have collected previously developed methods for automated parameter selection~\cite{weber2022statistical} and integrated them with global~\cite{sionkowski2024application} and local~\cite{okoniewska2025scalable} approaches to automated outlier detection. The initial version of the local approach in~\cite{okoniewska2025scalable} was elaborated in this article by allowing for comparison of sub-series of different sizes (dark rectangles instead of squares) and for the detection of multiple such rectangles on the plot. This set of methods is enriched by the random walk and scaling approach to recurrence plot analysis, using the Hurst exponent as a measure, in analogy to~\cite{ehrmann2015examination}. All methods are integrated into the algorithmic pipeline benchmark and validated.
This set of methods aims to automatically detect artifacts (e.g., outliers) and identify meaningful patterns in the data, as discussed in the following sections.

\subsection{Automatic parameter selection}

Following~\cite{weber2022statistical}, the key parameters in Eq.~\eqref{eq::m_matrix} are determined automatically during pre-processing. These include the \textit{delay time} $\tau$ and the \textit{embedding dimension} $d \ll \frac{N}{\tau}$.

The delay time $\tau$ is estimated using the first non-significant autocorrelation criterion~\cite{weber2022statistical}. For shifted sub-series $\vec{u}^{\tau'} = (x_1, \ldots, x_{N-\tau'})$ and $\vec{v}^{\tau'} = (x_{1+\tau'}, \ldots, x_N)$, we select the smallest lag $\tau'$ for which the correlation test is no longer statistically significant at the adopted significance level $\alpha$. Specifically, we choose the smallest $\tau'$ satisfying
\begin{equation}
p_{\mathrm{value}}(\tau') > \alpha,
\label{eq::tau_vs_alpha}
\end{equation}
and set $\tau = \tau'$. By default, $\alpha = 0.05$. The correlation measure can be selected from Pearson's, Spearman's, or Kendall's correlation coefficients. This criterion provides a heuristic for delay selection and should not be interpreted as proof of statistical independence between the shifted sub-series.

The embedding dimension $d$ is estimated using a modified criterion inspired by Cao's method~\cite{Cao}, given the previously determined delay $\tau$. Based on the embedded vectors defined in Eq.~\eqref{vector}, we compute
\begin{equation}
\bar{a}(d') = \frac{1}{N - \tau d'} \sum_{i = 1}^{N - \tau d'} \left(
\frac{\min_{j: \vec{y}_j^{(d'+1, \tau)} \neq \vec{y}_i^{(d'+1, \tau)}} D_{\text{Chebyshev}}(\vec{y}_i^{(d'+1, \tau)}, \vec{y}_j^{(d'+1, \tau)})}{\min_{j: \vec{y}_j^{(d', \tau)} \neq \vec{y}_i^{(d', \tau)}} D_{\text{Chebyshev}}(\vec{y}_i^{(d', \tau)}, \vec{y}_j^{(d', \tau)})}
\right),
\label{wsp_a_i_d}
\end{equation}
Unlike the original Cao method, which identifies the nearest neighbor in dimension $d'$ and tracks the distance to that same neighbor in dimension $d'+1$, the proposed implementation determines the minimum distances independently in the two embedding dimensions. The resulting function $\bar{a}(d')$ is then used to identify the saturation of the distance-ratio measure. Specifically, the embedding dimension $d$ is selected using the cutoff criterion~\cite{weber2022statistical}:
\begin{equation}
\frac{\bar{a}(d+1)}{\bar{a}(d)} \geq 1 - \varepsilon,
\end{equation}
where $\varepsilon$ is a small tolerance parameter (default $\varepsilon = 0.03$).

\begin{figure}
\includegraphics[width = 0.5\linewidth]{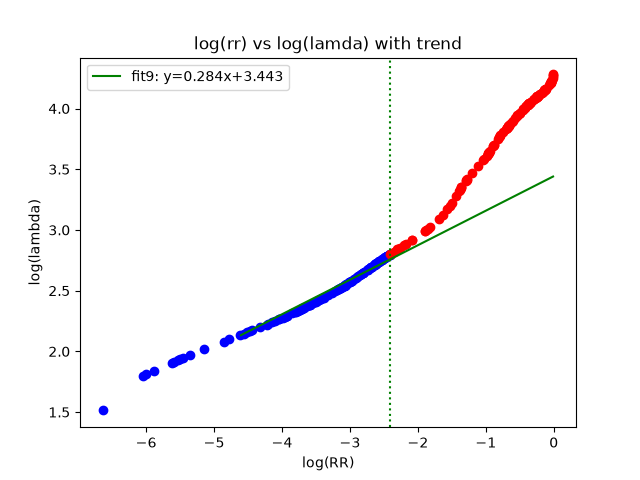}
\includegraphics[width = 0.5\linewidth]{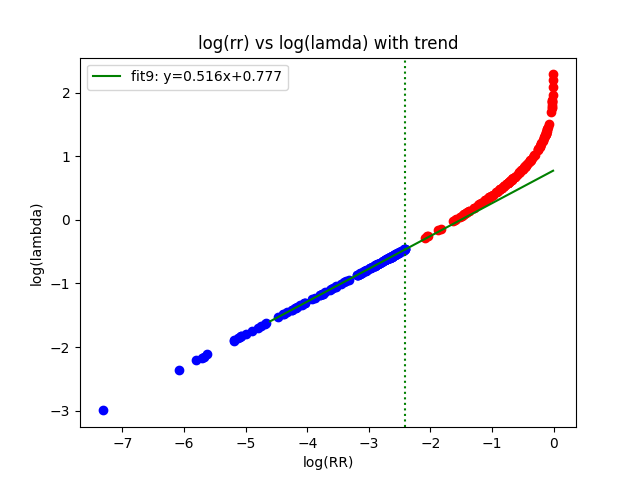}
\caption{Example of linear scaling region of $\log(\Lambda)$ vs. $\log(RR)$ using practical data from various fields. Climatic data \cite{okoniewska2025scalable} on the left, financial data (DAX index) on the right. The dotted horizontal line corresponds to $ RR=9\%$, which marks the boundary of the linear scaling regime and falls within the 5--10\% range commonly used in practical research.}\label{fig::RR}
\end{figure}

The determination of the \textit{recurrence threshold} $\Lambda$~\cite{YANG2015361} is related to the size of the attractor of the underlying dynamical system. Among various approaches, we identify the so-called \emph{scaling region}, defined as the range in which the relationship between $\log(\Lambda)$ and $\log(RR)$ is approximately linear~\cite{zbilut2002recurrence}. In practice, this region provides a suitable interval of $\Lambda$ values for stable and meaningful recurrence analysis. An example of such a scaling region is illustrated in Fig.~\ref{fig::RR} providing the basis for assessing the correct choice of the $\Lambda$ parameter.

The proposed scaling-based approach identifies ranges of recurrence thresholds $\Lambda$ associated with power-law scaling behavior. These ranges provide information about the sensitivity of recurrence structures to threshold selection and can guide the choice of a suitable threshold. However, the approach does not define a universal optimal threshold; the final value may be selected from the identified range according to the requirements of the particular analysis. In the subsequent analyses presented in this study, we use a recurrence rate of $RR = 9\%$ as the expert-based representative value for illustrative and comparative purposes. 

\subsection{Recurrence-plot-based outlier analysis}

We introduce two complementary approaches to outlier detection: a \emph{global} method, which identifies sub-series that differ most from the entire dataset, and a \emph{local} method, which detects pairs of mutually dissimilar sub-series.

\subsubsection{Global analysis: dark crosses}

A \emph{cross} centered at index $c$ with radius $r$ is associated with the index set $I_c = \{c-r, c-r+1, \ldots, c+r\}$ of length $2r+1$, and is defined as
\begin{equation}
\left(I_c \otimes \{1,2,\ldots \mathcal{N}\} \right) \cup \left( \{1,2,\ldots \mathcal{N}\} \otimes I_c \right).
\end{equation}
Such a structure highlights a sub-series that is highly dissimilar from the rest of the data. We identify \emph{dark crosses} by searching for center--radius pairs $(c, r)$ that maximize the weight
\begin{equation}
w(c, r) = \sum_{i = 1}^{\mathcal{N}} \sum_{j = c-r}^{c+r} m_{i,j},
\end{equation}
i.e., regions with the highest concentration of non-recurrent points. Details of the detection procedure are provided in~\ref{sec:appendixB} (cross has width $2r+1$, symmetric around center $c$). The cross is defined as the sum of the vertical and horizontal arms, whereas $w(c,r)$ sums only a single strip of the matrix, as the symmetry of $M$ is utilized.

\subsubsection{Local analysis: dark rectangles and squares}

Local anomalies are identified via \emph{dark rectangles}, which correspond to pairs of sub-series that are mutually distant. Formally, we seek index sets $I = \{i, \ldots, i + s_x\}$ and $I' = \{i', \ldots, i' + s_y\}$ that maximize the sum over the submatrix ${ m_{i,i'} : (i,i') \in I \otimes I' }$, subject to the constraint that both sets are non-trivial (i.e., larger than a single point or line). Such regions represent pairs of highly dissimilar sub-series in Eq.~\eqref{vector}.

To detect these structures, we employ a genetic algorithm extending the approach proposed in~\cite{okoniewska2025scalable}. The fitness function is based on the density of non-recurrent points (ones) within the candidate rectangle, combined with a normalized area term. The former favors regions containing a high proportion of mutually distant states, while the latter encourages the detection of sufficiently large regions. The parameter $w$ controls the relative importance of these two objectives. This ensures that detected regions are both significant and sufficiently large. Details are given in~\ref{sec:appendixA}. To identify multiple dissimilar regions, we apply a recursive procedure:
\begin{enumerate}
\item detect the most significant rectangle,
\item record it and exclude its region from further search,
\item repeat until a stopping criterion is met.
\end{enumerate}

For completeness, the framework also supports detection of \emph{dark squares}, corresponding to pairs of sub-series of equal length.

\subsection{Scaling analysis}

Recurrence plots were originally developed to study complex dynamical systems exhibiting non-trivial scaling behavior. This naturally motivates the analysis of multiscale and fractal properties of recurrence plot representations.

To this end, we adopt a random-walk-based power-scaling approach, similar to methods used in image analysis~\cite{zghidi2015image}, e.g., for textile structures~\cite{ehrmann2015examination}. Specifically, we interpret the recurrence matrix $M$ (Eq.~\eqref{eq::m_matrix}) as a binary grid, where zeros correspond to forbidden nodes and ones to accessible nodes. Each node $m_{i,i'}$ is connected to its four nearest neighbors ($m_{i,i'-1}$, $m_{i,i'+1}$, $m_{i-1,i'}$, $m_{i+1,i'}$), assuming cyclic boundary conditions.

On this grid, we perform discrete random walks. At each step, the walker moves with equal probability to one of the accessible neighboring nodes. Probabilities are renormalized over accessible neighbors so that the walker always moves (the self-loop may only appear if the isolated point is selected as the starting point of the walk for probability alignment).


To analyze the behavior of the random walk, we consider two complementary characteristics: the \textit{Hurst exponent} (capturing scaling properties) and \textit{visualization} (illustrating the trajectory of the walk). 

The Hurst exponent is estimated using two methods. The first is based on the mean squared displacement (MSD) of the walker: $\mathbb{E}[\|\mathbf{X}_{t+\tau} - \mathbf{X}_t\|^2] \propto \tau^{2H}$, where $\|\cdot\|$ denotes the Euclidean norm (the generalization to moments other than $2$ is straightforward~\cite{blachowicz2016statistical}). The MSD is computed both per axis (1D) and jointly in 2D; see Algorithm~\ref{alg:hurst} for the 2D approach. The second method is the rescaled range (R/S)~\cite{mandelbrot1969some}, applied independently to the $x$ and $y$ coordinate series; see Algorithm~\ref{alg:hurst_rs}. For a regular square lattice, the expected value is $H = 1/2$, corresponding to standard diffusion.

In contrast, structured patterns in recurrence plots may introduce constraints analogous to fractal-like obstacles. This can lead to subdiffusive behavior, characterized by $H < 1/2$, reflecting slower spreading of the random walk~\cite{havlin1987diffusion}.


\section{Software implementation}\label{sec::implementation}

The framework is implemented in Python 3.14 and uses external libraries
for numerical computation, statistical analysis, data processing, and
visualization. Its dependencies are specified in a machine-readable
requirements file, facilitating reproducible installation of the software
environment. The source code is maintained under version control and is
organized as reusable modules together with command-line entry points for
the main analysis workflows.

\subsection{Software architecture}

The package is organized around a central data model and a set of task-specific modules. The core class \texttt{RecurrencePlot} (\texttt{rplot.py}) stores the binary recurrence matrix as a bitmap, exposes patch and query operations, and hosts the cross detection, random walk, and Hurst estimation routines. Construction of the matrix is delegated to \texttt{RecurrencePlotGenerator} (\texttt{rplotgenerator.py}), which computes pairwise distances between phase-space vectors and applies the recurrence threshold. Phase-space reconstruction and automatic parameter selection ($\tau$ and $d$) are handled by \texttt{TimeSeries} (\texttt{timeseries.py}). Shape detection is split between \texttt{shapes.py}, which defines the \texttt{Rectangle} and \texttt{Square} geometry and genetic operators (crossover, mutation), and \texttt{genetic.py}, which implements the evolutionary optimization loop. Three command-line entry points --- \texttt{cross\_detection.py}, \texttt{square\_detection.py}, and \texttt{rectangle\_detection.py} --- tie these components together into end-to-end analysis pipelines with pickle-based caching of computed plots. Auxiliary modules provide supporting functionality: \texttt{helpers.py} supplies file I/O and normalization utilities; \texttt{walks.py} orchestrates random walk generation, Hurst computation, JSON export, and image annotation; \texttt{axes.py} overlays labeled axes on saved images; \texttt{clickerapp.py} provides an interactive GUI for coordinate inspection; and \texttt{regressors.py} collects linear and quadratic regression helpers used in scaling analysis.

\subsection{Input data format}

The package accepts univariate time series as plain-text files, with one floating-point value per line (decimal point notation). Each value corresponds to a single observation of the time series $\vec{x}$ in Eq.~\eqref{eq::series}. The length $N$ of the series is determined at read time and must satisfy $N > \tau (d-1)$ so that at least one reconstructed vector in Eq.~\eqref{vector} can be formed. For axis annotation, an optional label file of identical length may be provided, with one string label per line; label count is required to match $N$. No header rows, separators, or metadata fields are expected in either file.

\section{Simulation study and validation}\label{sec::validation}

In this section, we evaluate the proposed recurrence-plot analysis framework through a series of numerical experiments and applications to real-world time series. We first use synthetic data to assess the robustness of automatic parameter estimation under controlled conditions. We then consider meteorological and financial time series to demonstrate the applicability of the proposed methods to real-world data and to investigate their ability to identify anomalous patterns, structural changes, and non-trivial dynamical properties.

\subsection{Artificial time series}

To assess the robustness of the automatic estimation of recurrence plot parameters, particularly the delay time ($\tau$) and embedding dimension ($d$), we consider synthetic periodic signals with varying noise intensities. The noise is modeled using a random variable $W$ sampled from the standard normal distribution. The resulting time series is defined as
\begin{equation}
x = (x_1, x_2, \ldots, x_{TC}), \quad
x_i =
\begin{cases}
\sin\left(\frac{2 \pi (i-1)}{T}\right) + \nu W_i & \text{if sine case}, \\
\cos\left(\frac{2 \pi (i-1)}{T}\right) + \nu W_i & \text{if cosine case},
\end{cases}
\end{equation}
where $T$ denotes the signal period, $C$ the number of cycles, and $\nu$ the noise intensity.

Using these synthetic signals, we estimate $\tau$ and $d$ automatically. The results are presented in Tab.~\ref{tab::art_data}. In all but two cases, the estimated parameters are $\tau = T/4$ and $d = 7$. Consequently, each reconstructed vector spans a temporal interval of $\tau(d-1) = 3T/2$, corresponding to one and a half periods of the original signal. The only exception occur for cosine signals with $T = 100$ and $C = 10$, where both estimated parameters differ by one from their otherwise consistent values.

Overall, these results demonstrate the robustness of the proposed parameter estimation procedure, yielding values that are consistent with the underlying periodic structure of the analyzed signals, even in the presence of noise. Following this initial validation on synthetic data, we proceed to evaluate the proposed methods on real-world time series from diverse domains, including meteorological and financial data.

\begin{table}[ht!]
\caption{The estimation of $d$ and $\tau$ values for various generated artificial series.}
\label{tab::art_data}
\centering
\begin{tabular}{|llllll|llllll|}
\hline
\multicolumn{6}{|l|}{sine case}& \multicolumn{6}{l|}{cosine case}\\ \hline
\multicolumn{1}{|l|}{$T$} & \multicolumn{1}{l|}{$C$}& \multicolumn{1}{l|}{$\nu$} & \multicolumn{1}{l|}{$\tau$} & \multicolumn{1}{l|}{$d$} & $(d-1) \tau$ & \multicolumn{1}{l|}{$T$} & \multicolumn{1}{l|}{$C$}& \multicolumn{1}{l|}{$\nu$} & \multicolumn{1}{l|}{$\tau$} & \multicolumn{1}{l|}{$d$} & $(d-1) \tau$ \\ \hline
\multicolumn{1}{|l|}{$60$}& \multicolumn{1}{l|}{$10$} & \multicolumn{1}{l|}{$0.001$} & \multicolumn{1}{l|}{$15$} & \multicolumn{1}{l|}{$7$} & $90$ & \multicolumn{1}{l|}{$60$}& \multicolumn{1}{l|}{$10$} & \multicolumn{1}{l|}{$0.001$} & \multicolumn{1}{l|}{$15$} & \multicolumn{1}{l|}{$7$} & $90$ \\ \hline
\multicolumn{1}{|l|}{$60$}& \multicolumn{1}{l|}{$10$} & \multicolumn{1}{l|}{$0.025$} & \multicolumn{1}{l|}{$15$} & \multicolumn{1}{l|}{$7$} & $90$ & \multicolumn{1}{l|}{$60$}& \multicolumn{1}{l|}{$10$} & \multicolumn{1}{l|}{$0.025$} & \multicolumn{1}{l|}{$15$} & \multicolumn{1}{l|}{$7$} & $90$ \\ \hline
\multicolumn{1}{|l|}{$60$}& \multicolumn{1}{l|}{$20$} & \multicolumn{1}{l|}{$0.001$} & \multicolumn{1}{l|}{$15$} & \multicolumn{1}{l|}{$7$} & $90$ & \multicolumn{1}{l|}{$60$}& \multicolumn{1}{l|}{$20$} & \multicolumn{1}{l|}{$0.001$} & \multicolumn{1}{l|}{$15$} & \multicolumn{1}{l|}{$7$} & $90$ \\ \hline
\multicolumn{1}{|l|}{$60$}& \multicolumn{1}{l|}{$20$} & \multicolumn{1}{l|}{$0.025$} & \multicolumn{1}{l|}{$15$} & \multicolumn{1}{l|}{$7$} & $90$ & \multicolumn{1}{l|}{$60$}& \multicolumn{1}{l|}{$20$} & \multicolumn{1}{l|}{$0.025$} & \multicolumn{1}{l|}{$15$} & \multicolumn{1}{l|}{$7$} & $90$ \\ \hline
\multicolumn{1}{|l|}{$100$} & \multicolumn{1}{l|}{$10$} & \multicolumn{1}{l|}{$0.001$} & \multicolumn{1}{l|}{$25$} & \multicolumn{1}{l|}{$7$} & $150$& \multicolumn{1}{l|}{$100$} & \multicolumn{1}{l|}{$10$} & \multicolumn{1}{l|}{$0.001$} & \multicolumn{1}{l|}{$24$} & \multicolumn{1}{l|}{$8$} & $168$\\ \hline
\multicolumn{1}{|l|}{$100$} & \multicolumn{1}{l|}{$10$} & \multicolumn{1}{l|}{$0.025$} & \multicolumn{1}{l|}{$25$} & \multicolumn{1}{l|}{$7$} & $150$& \multicolumn{1}{l|}{$100$} & \multicolumn{1}{l|}{$10$} & \multicolumn{1}{l|}{$0.025$} & \multicolumn{1}{l|}{$24$} & \multicolumn{1}{l|}{$8$} & $168$\\ \hline
\multicolumn{1}{|l|}{$100$} & \multicolumn{1}{l|}{$20$} & \multicolumn{1}{l|}{$0.001$} & \multicolumn{1}{l|}{$25$} & \multicolumn{1}{l|}{$7$} & $150$& \multicolumn{1}{l|}{$100$} & \multicolumn{1}{l|}{$20$} & \multicolumn{1}{l|}{$0.001$} & \multicolumn{1}{l|}{$25$} & \multicolumn{1}{l|}{$7$} & $150$\\ \hline
\multicolumn{1}{|l|}{$100$} & \multicolumn{1}{l|}{$20$} & \multicolumn{1}{l|}{$0.025$} & \multicolumn{1}{l|}{$25$} & \multicolumn{1}{l|}{$7$} & $150$& \multicolumn{1}{l|}{$100$} & \multicolumn{1}{l|}{$20$} & \multicolumn{1}{l|}{$0.025$} & \multicolumn{1}{l|}{$25$} & \multicolumn{1}{l|}{$7$} & $150$\\ \hline
\end{tabular}
\end{table}

\subsection{Meteorological time series}

Following~\cite{okoniewska2025scalable}, we analyzed UTCI time series recorded at three meteorological stations in Poland, namely Kraków, Poznań, and Kołobrzeg. The UTCI~\cite{blazejczyk2023} is a univariate index designed to characterize the effects of environmental conditions on human thermal comfort and physiological stress. It combines several meteorological variables, including air temperature, humidity, wind speed, and radiation, into a single measure expressed as an equivalent temperature in degrees Celsius ($^\circ$C). The resulting values are used to classify thermal conditions across a range of categories, from extreme cold stress to extreme heat stress.

The UTCI provides an interesting example of a meteorological time series because it integrates the effects of several interacting environmental variables into a single temporal signal~\cite{blazejczyk2010, blazejczyk2023}. Its evolution reflects changes in atmospheric conditions and may exhibit periodic patterns, abrupt fluctuations, and transitions between different thermal-stress regimes. 

For all three locations, the automatic parameter estimation procedure yielded the same values, $\tau=3$ and $d=9$. Using the convention that $d$ denotes the number of embedded components, the resulting delay vectors are
\begin{equation}
\vec{y}_i =
(x_i, x_{i+3}, x_{i+6}, \ldots, x_{i+24}).
\end{equation}
Thus, each reconstructed vector contains nine observations spanning 24 months. This two-year embedding window allows the analysis to account for temporal dependencies over multiple seasonal cycles, which is particularly relevant for meteorological data.

\begin{figure}[ht]
\centering
\includegraphics[width=0.49\linewidth]{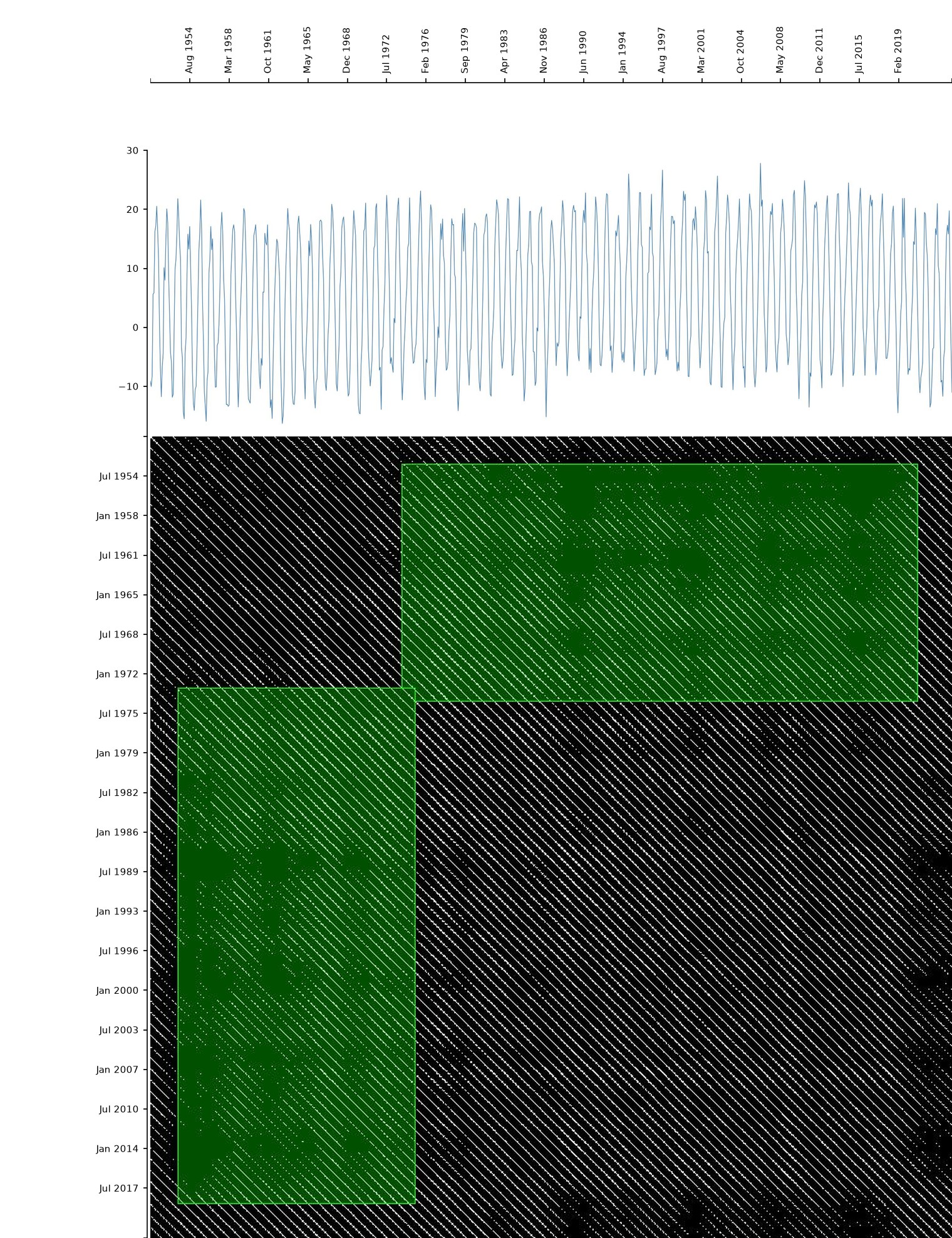}
\includegraphics[width=0.49\linewidth]{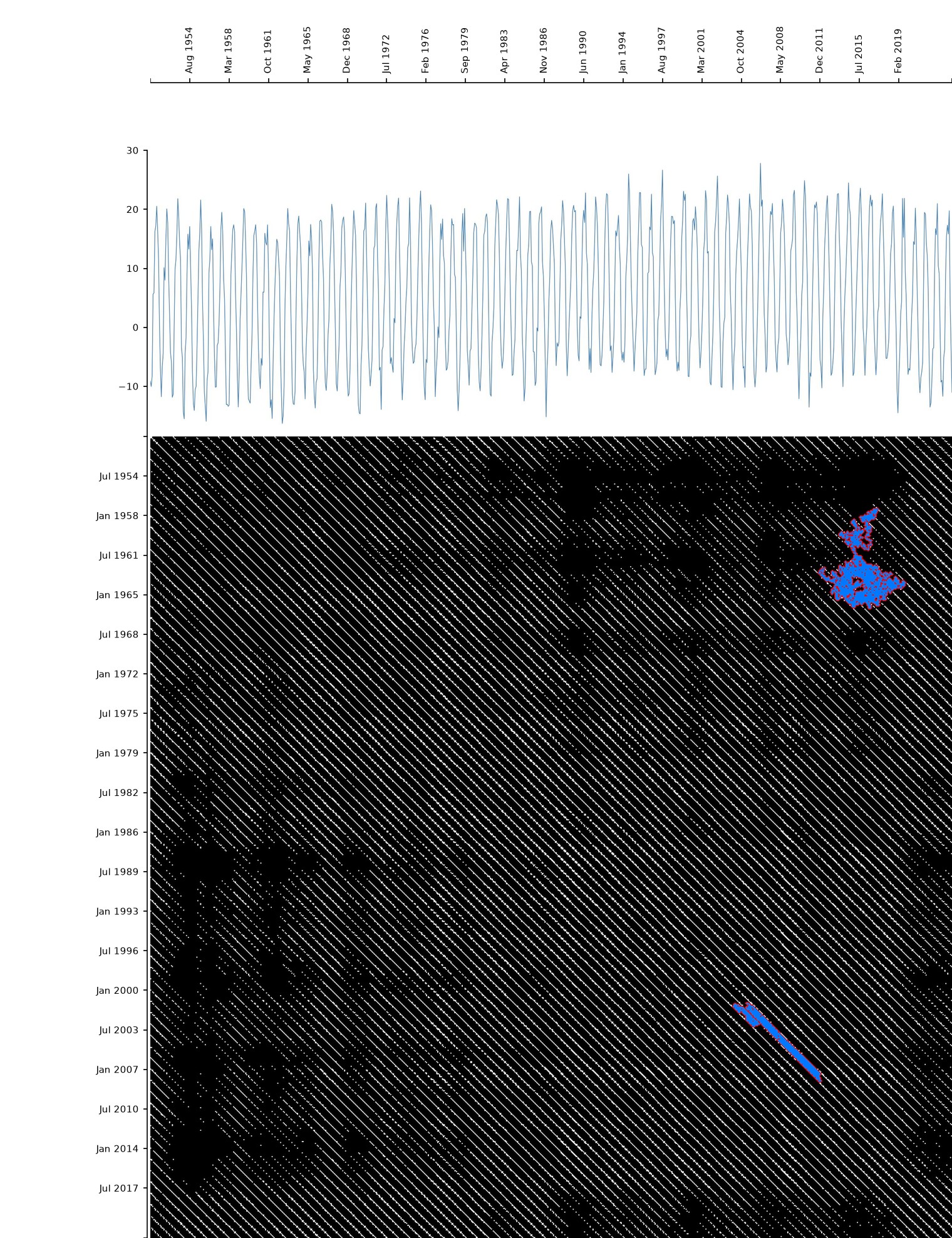}
\caption{UTCI time series from Kołobrzeg (1951--2023)~\cite{okoniewska2025scalable}: detected rectangles (left) and random walks (right). The estimated Hurst exponents are $H=0.48$ inside the rectangle (top right) and $H=0.43$ outside it (bottom right).}
\label{fig::h_walk}
\end{figure}

Applying recurrence-plot analysis to this index therefore allows us to investigate the temporal structure of these variations and identify periods characterized by unusual or recurring dynamical patterns. The left panel in Fig.~\ref{fig::h_walk} presents the results of this analysis for the selected location (Kołobrzeg).

The detected dark rectangle indicates that the UTCI time series, for the selected location, recorded between 1973 and 2020, differs most strongly from the data recorded during the preceding period, 1952--1973. This pattern suggests a transition around 1973 between two periods with distinct statistical characteristics. The observation is consistent with the findings reported in~\cite{okoniewska2025scalable}, providing further evidence that the proposed method can identify structural changes in long-term meteorological time series.

To further investigate the dynamical properties of the detected patterns, we estimated the Hurst exponent ($H$) using the mean-square displacement (MSD) method, considering the displacement in both dimensions of the planar random walk applied to the UTCI recurrence plot. For illustrative purposes, as shown in the right panel of Fig.~\ref{fig::h_walk}, we performed two random walks, each consisting of 10,000 steps: one starting inside the rectangle identified in the previous analysis and the other starting outside it. The random walk starting inside the rectangle yielded $H=0.48$, whereas the walk starting outside the rectangle yielded $H=0.43$. These estimates should be interpreted as illustrative observations rather than evidence of a statistically significant difference, since the variability of the estimates has not been assessed.

Nevertheless, the results suggest that the Hurst exponent may serve as a complementary feature for characterizing spatial patterns in recurrence plots. In the context of random walks, normal diffusion is characterized by a mean-square displacement that grows linearly with time, corresponding to $H=0.5$ under the scaling relation used here. In contrast, subdiffusive behavior is characterized by slower-than-linear growth of the MSD and, under the corresponding scaling interpretation, by $H<0.5$. Such behavior can arise in disordered or heterogeneous environments, where obstacles and spatial constraints hinder the movement of random walkers~\cite{havlin1987diffusion,blachowicz2016statistical,bouchaud1990anomalous,metzler2000random}. Consequently, differences in the estimated Hurst exponents may provide additional information about the spatial organization of recurrence patterns and the constraints imposed on random-walk dynamics.

\subsection{Financial time series}

To evaluate our approach on real-world data, we first consider the opening values of the DAX index, which tracks the performance of major companies listed on the Frankfurt Stock Exchange (Deutsche Börse). Rather than analyzing the raw index values, we focus on the percentage changes between consecutive trading sessions, calculated as
\begin{equation}
x_t^{(r)} = \frac{x_t^{(p)} - x_{t-1}^{(p)}}{x_{t-1}^{(p)}} \cdot 100 \%,
\end{equation}
where $x_t^{(p)}$ denotes the opening value of the DAX index at trading session $t$, and $x_t^{(r)}$ represents the corresponding percentage return. This transformation allows us to focus on relative changes in the index rather than its absolute level.

\begin{figure}
\makebox[0.5\linewidth][c]{%
\hspace{-0.05\linewidth}
\includegraphics[width=0.5\linewidth]{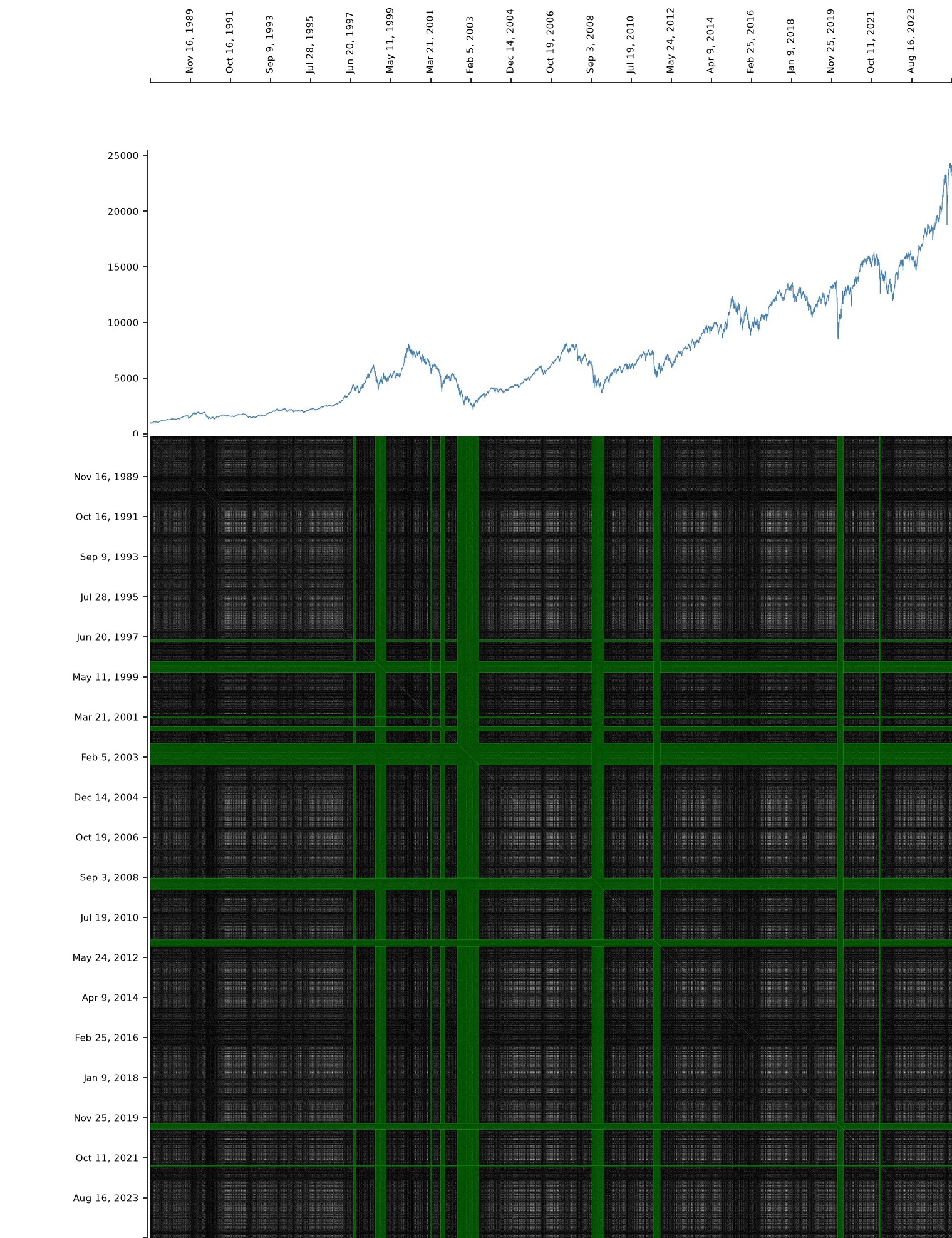}
}
\makebox[0.5\linewidth][c]{%
\hspace{-0.05\linewidth}
\includegraphics[width=0.5\linewidth]{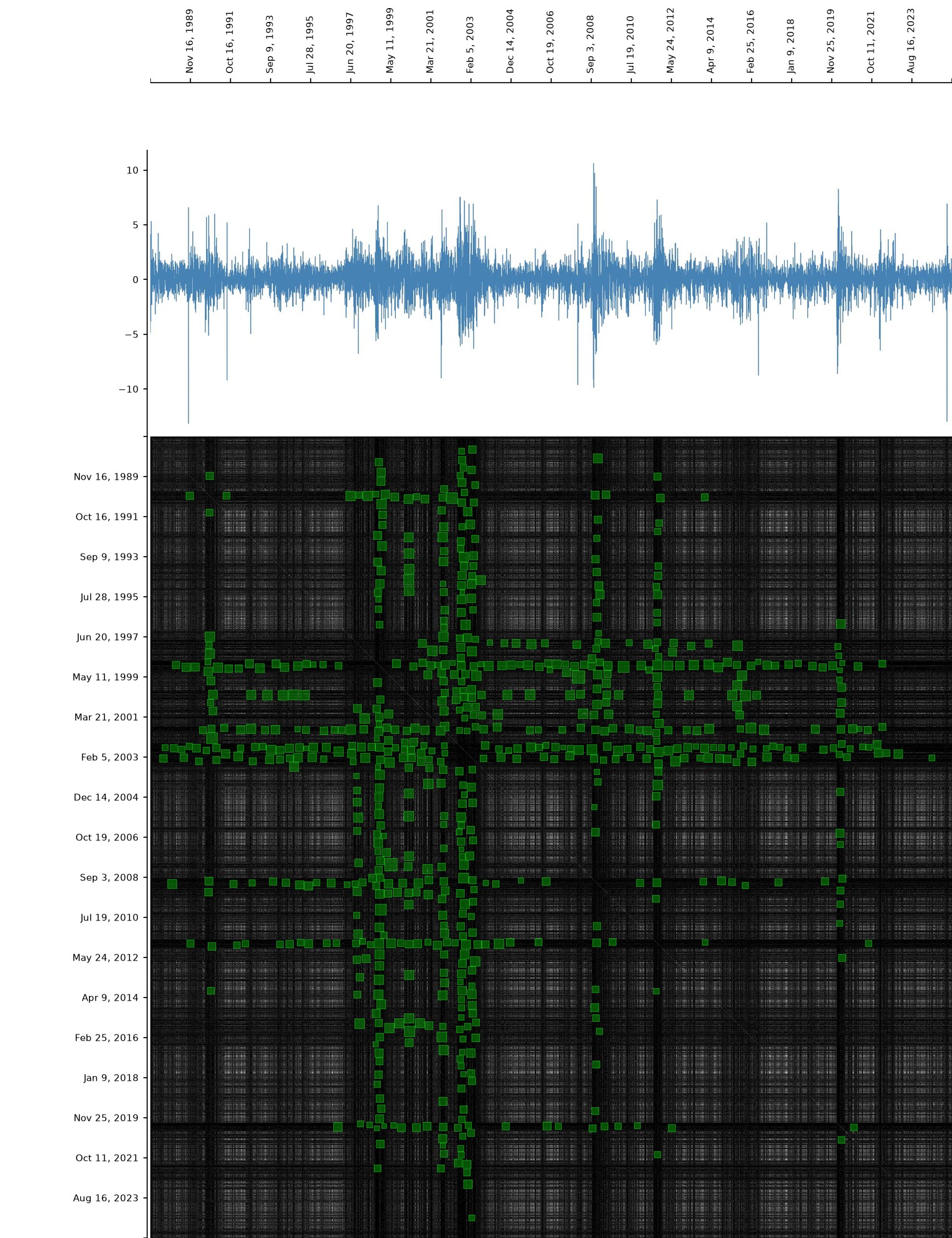}
}
\caption{Analysis of financial data: DAX index values (top-left) and increments (top-right). Cross detection with a threshold of 2.0 (bottom-left); square detection (bottom-right).}\label{fig::crosses_dax}
\end{figure}

The results of the cross analysis (bottom-left panel in Fig.~\ref{fig::crosses_dax}) reveal several periods associated with increased variability in the DAX index increments, often coinciding with local minima in the index value. Such patterns are consistent with well-documented properties of financial time series, including volatility clustering, extreme price fluctuations, and changes in volatility regimes~\cite{cont2001empirical,guo2006identifying}. Previous studies have also investigated the relationship between volatility dynamics, market instability, and stock-market crashes~\cite{sornette1996stock,domino2012use,sornette2018volatility}. In a complementary line of research, Grech and Mazur~\cite{grech2004crash} and Grech and Pamuła~\cite{grechpamula2008hurst} examined changes in the local Hurst exponent and fractal properties of financial time series in the vicinity of major market crashes. Their findings suggest that changes in the temporal structure of financial returns may provide additional information about periods of market instability. Although these studies employ a different analytical approach, they support the broader observation that financial-market dynamics can change substantially around turbulent market episodes. In this context, the detected crosses provide a visual indication of periods in which the dynamics of the DAX index increments differ substantially from those observed across the remainder of the time series.

The square analysis (bottom-right panel in Fig.~\ref{fig::crosses_dax}) identifies a larger number of anomalous regions, many of which collectively form a cross-like structure spanning the period from June 1997 to February 2003. This interval encompasses a particularly turbulent phase in the history of the DAX, Germany's leading stock market index. The beginning of this period coincides with a significant structural break in German stock-market volatility identified by Stapf and Werner~\cite{stapfwerner2003dax}, who report an increase in both volatility and its persistence from 1997 onwards. The subsequent years were marked by a strong expansion of equity markets, growing speculative interest in technology companies, and, eventually, a pronounced market correction. In particular, the DAX reached a peak of 8,136.16 points in March 2000 before falling to 2,202.96 points by 12 March 2003~\cite{deutscheboerse_dax_history}. This decline followed the bursting of the dot-com bubble, which was associated with the rapid rise and subsequent collapse of valuations of internet-related companies~\cite{ofek2003dotcom}. The German experience was also reflected in the rise and fall of the Neuer Markt, a stock-market segment established for young, high-technology companies, which opened in March 1997 and closed in June 2003~\cite{vonkalckreuth2010bubbles}. The concentration of detected squares within this broader interval therefore suggests that the proposed method captures periods of substantial structural change in the index dynamics, including episodes of heightened volatility and abrupt market movements.

\section{Computational performance}\label{sec::performance}

We evaluated the computational performance of the proposed package using time series of different lengths, ranging from 250 to 4,000 samples. The benchmark included synthetic signals (sine, cosine, white noise, and correlated noise), as well as a real-world dataset (UTCI time series in particular) containing $876$ samples. All experiments were performed using a single CPU core of an AMD EPYC 7713 64-Core Processor.

\begin{figure}[ht]
\centering
\includegraphics[width=\linewidth]{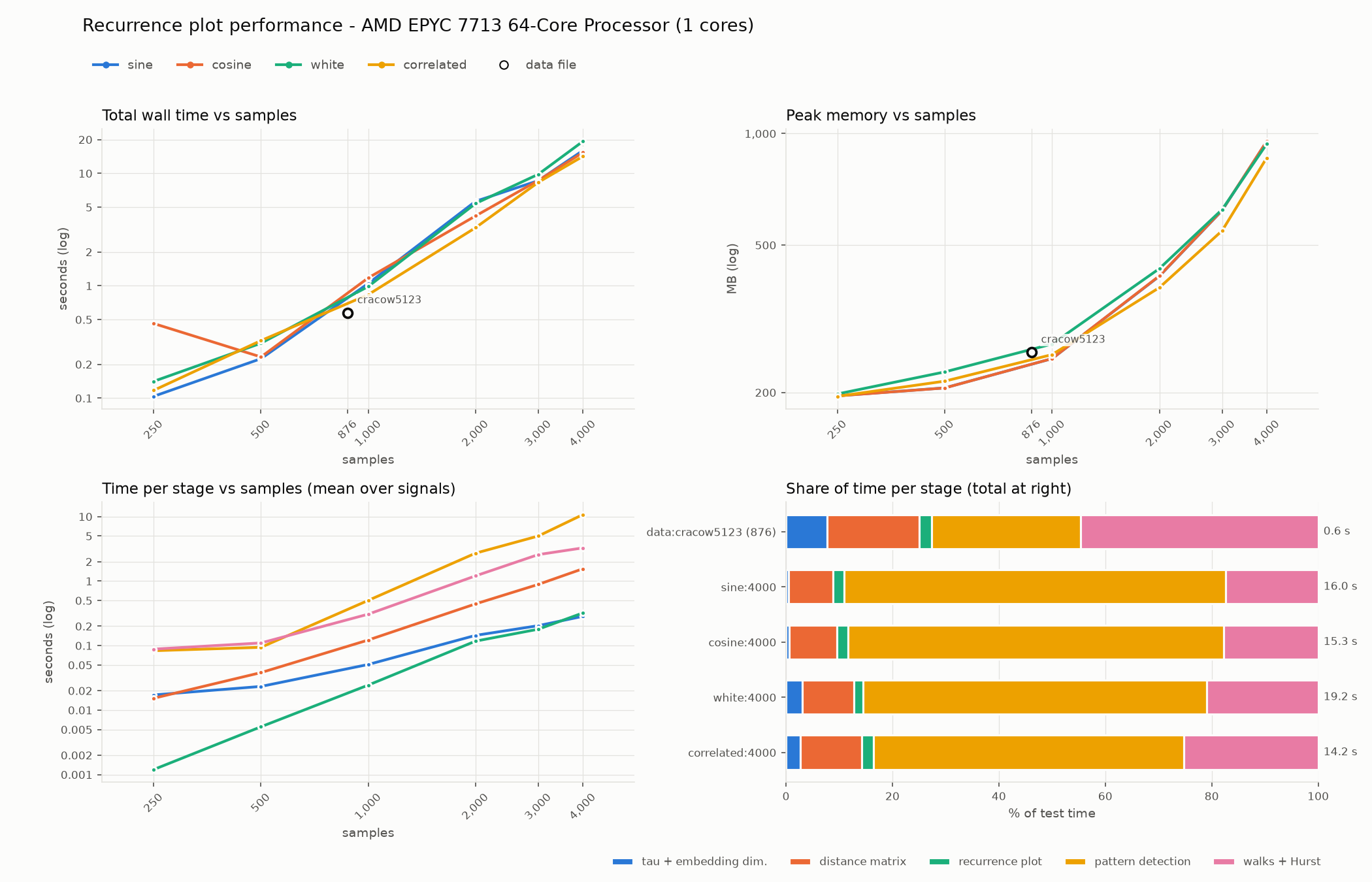}
\caption{Computational performance of the proposed recurrence plot workflow on an AMD EPYC 7713 64-Core Processor using a single CPU core. The panels show total wall-clock time, peak memory consumption, execution time per computational stage, and the relative contribution of individual stages for synthetic signals and a real-world dataset (876 samples).}
\label{fig::performance}
\end{figure}

Figure~\ref{fig::performance} presents the measured wall-clock time, peak memory consumption, and the contribution of individual computational stages to the total execution time. For the synthetic signals containing 4,000 samples, the total execution time ranged from approximately 14 to 19 seconds, depending on the signal type. The real-world dataset containing 876 samples required approximately 0.6 seconds.

Peak memory consumption also increased with the length of the input series. For the largest synthetic test cases, it reached approximately 0.9--1.0 GB. This increase is consistent with the memory requirements of recurrence analysis, particularly the construction and processing of pairwise distance and recurrence matrices. The stage-wise breakdown shows that pattern detection and random-walk analysis with Hurst exponent estimation account for substantial portions of the total execution time. Their relative contributions vary depending on the input signal. The time required for phase-space reconstruction and embedding, distance matrix computation, and recurrence plot construction is comparatively smaller.

These results characterize the computational requirements of the proposed workflow for time series of different lengths and illustrate the importance of memory-efficient implementations when processing larger datasets.
 
\section{Discussion and Conclusions}
\label{sec::impact}

We recognize that recurrence plots are an important tool in many fields of time series analysis. Hereby, we have undertaken the successful task of making recurrence plot performance and analysis more objective from the perspective of automatic (computer-based) inference. This approach is demonstrated across various datasets. 

\subsection{Practical implications}

The analysis of existing approaches to recurrence plot construction and interpretation reveals several limitations. First, the selection of key parameters, particularly the \emph{delay time} and \emph{embedding dimension}, remains an important and potentially challenging aspect of phase-space reconstruction. Although established methods have been proposed for estimating these parameters~\cite{fraser1986independent,kennel1992determining,Cao}, their selection and application may still require additional methodological decisions and user intervention. Second, recurrence plot analysis often relies on visual inspection and expert interpretation, which can introduce subjectivity and limit reproducibility~\cite{casdagli1997recurrence,MarwanRomanoThielKurths2007,goswami2019brief}. By combining automatic parameter estimation with computational analysis methods, our approach aims to make recurrence plot construction and interpretation more systematic and reproducible.

At the same time, we preserve the value of expert intuition through random-walk-based visualization tools. These visualizations provide an additional perspective on the spatial organization of recurrence patterns and may reveal structures that are not readily captured by standard quantitative measures. The use of random walks for analyzing complex spatial structures has also been explored in other application areas, including image analysis and textile characterization~\cite{ehrmann2015examination,zghidi2015image,blachowicz2016statistical}.

The proposed framework integrates multiple recurrence plot analysis methods within a single software package, allowing users to compare their results and investigate which techniques reveal the most informative features for a given dataset. Existing software packages, such as PyRQA, crqa, and pyunicorn, provide important functionality for recurrence quantification and nonlinear time-series analysis~\cite{rawald2017pyrqa,coco2021crqa,donges2015pyunicorn}. Our framework complements these tools by combining automatic parameter estimation with additional approaches to pattern detection and random-walk-based analysis. The computational performance evaluation presented in Section~\ref{sec::performance} further characterizes the computational costs and resource requirements of the proposed workflow. Moreover, its modular design facilitates the implementation and evaluation of further methodological extensions.

Finally, the integration of automated pattern detection with nonlinear dynamical systems analysis creates opportunities for further research, particularly through the application of image-processing and machine-learning techniques to recurrence plots. Recent work has demonstrated the potential of combining recurrence plot representations with convolutional neural networks for biomedical signal classification~\cite{huang2023eeg}. Such approaches could be extended to the detection and classification of complex recurrence structures, potentially supporting the identification of dynamical changes across different application domains. Previous studies have demonstrated the potential of nonlinear time-series analysis for identifying patterns in physiological signals, including pupil diameter fluctuations during insight tasks~\cite{vasquez2023nonlinearity}. Furthermore, recurrence plot representations have been combined with convolutional neural networks for biomedical signal classification~\cite{huang2023eeg}. These developments motivate further investigation of computer-vision methods for automatically detecting characteristic recurrence structures and identifying dynamical changes across different application domains.

\subsection{Limitations and future work}

This research introduces an automated framework for recurrence plot construction and analysis, reducing the need for manual parameter selection. However, further work is needed to integrate the estimation of all relevant parameters ($d$, $\tau$, and $\Lambda$) into a unified procedure. Although established approaches address the selection of embedding parameters~\cite{fraser1986independent,kennel1992determining,Cao}, and methods for selecting recurrence thresholds have also been investigated~\cite{YANG2015361}, developing a common selection criterion applicable across all stages of the analysis remains an important challenge.

Future work will also investigate how different noise characteristics, including white, pink, and brown noise, affect recurrence plot structures and the reliability of recurrence-based measures. The influence of long-range correlations and scaling properties in time series has been studied in other contexts~\cite{mandelbrot1969some}, providing a broader motivation for this investigation. Particular attention will be given to short time series, for which phase-space reconstruction and reliable statistical analysis can be especially challenging. This issue is closely related to the selection of embedding parameters and the amount of information available for reconstructing the underlying dynamics~\cite{takens1981detecting,MarwanRomanoThielKurths2007}.

\section*{Declaration of competing interest}
No conflict of interest exists:
We wish to confirm that there are no known conflicts of interest associated with this publication.

\section*{Funding}
This research did not receive any specific grant from funding agencies
in the public, commercial, or not-for-profit sectors.

\section*{Code availability}

The source code corresponding to version v1.0.0 of the software described
in this article is available at
\url{https://github.com/iitis/recurrence-plot}. The software is distributed
under the Apache license and maintained using Git. The complete list of
Python dependencies is provided in the repository's
\texttt{requirements.txt} file. Installation instructions, usage examples,
and additional documentation are available in the project README.
Data used in the research are available in the above-mentioned repository.

\section*{Declaration of generative AI and AI-assisted technologies in the manuscript preparation process}

During the preparation of this work, the authors used ChatGPT, developed by OpenAI, to support manuscript preparation, including improving the structure of selected sections, enhancing the clarity and flow of English-language text, and making descriptions more readable and coherent. Claude, developed by Anthropic, was used to review and refactor the codebase. After using these tools, the authors reviewed, edited, and verified the content as needed and take full responsibility for the content of the published article.

\section*{Acknowledgments}

The authors would like to thank Monika Okoniewska for supplying meteorological data and Natalia Kruszewska for interesting discussions on further research directions.

\appendix
\section{Algorithms for rectangle detection}\label{sec:appendixA}

\begin{algorithm}[H]
\caption{Fitness function}\label{alg:squareff}
\begin{algorithmic}
\STATE \textbf{let} rectangle $:= (x_1, x_2, y_1, y_2) $
\STATE \textbf{let} $M := [m_{i, i'}], m_{i, i'} = m_{i', i} \in \{0,1\}$, $N \times N$ matrix
\STATE 
\STATE {\textsc{Fitness}}$(rectangle, w ,M)$
\STATE \hspace{0.5cm} \textbf{let} $ area = (x_2 - x_1 + 1) \cdot (y_2 - y_1 + 1) $
\STATE \hspace{0.5cm} \textbf{let} $ Normalized\_Area = \frac{area}{N^2} $
\STATE \hspace{0.5cm}\textbf{return} $w \cdot Density(rectangle,M) + (1-w) \cdot Normalized\_Area $
\STATE
\STATE {\textsc{Density}}$(rectangle, M)$
\STATE \hspace{0.5cm} \textbf{let} $ area = (x_2 - x_1 + 1) \cdot (y_2 - y_1 + 1)$
\STATE \hspace{0.5cm} \textbf{let} $ ones = \sum_{i=x_1+1}^{x_2-1}\sum_{i'=y_1+1}^{y_2-1}m_{i,i'}$
\STATE \hspace{0.5cm}\textbf{return} $\frac{ones}{area}$
\end{algorithmic}
\end{algorithm}

\begin{algorithm}[H]
\caption{Make offspring}\label{alg:square_auxiliary}
\begin{algorithmic}
\STATE {\textsc{Offspring}}$(rectangle_1, rectangle_2)$
\STATE \hspace{0.5cm} \textbf{let} $ \alpha = random( Uniform([0,1]) )$
\STATE \hspace{0.5cm} \textbf{let} $ x_1 = \alpha \cdot rectangle_1.x_1 + (1-\alpha)\cdot rectangle_2.x_1 $
\STATE \hspace{0.5cm} \textbf{let} $ x_2 = \alpha \cdot rectangle_1.x_2 + (1-\alpha)\cdot rectangle_2.x_2 $
\STATE \hspace{0.5cm} \textbf{let} $ y_1 = \alpha \cdot rectangle_1.y_1 + (1-\alpha)\cdot rectangle_2.y_1 $
\STATE \hspace{0.5cm} \textbf{let} $ y_2 = \alpha \cdot rectangle_1.y_2 + (1-\alpha)\cdot rectangle_2.y_2 $
\STATE \hspace{0.5cm} \textbf{let} $ d_x = \max(1, \lfloor 0.15 \cdot (x_2 - x_1 + 1) \rfloor)$
\STATE \hspace{0.5cm} \textbf{let} $ d_y = \max(1, \lfloor 0.15 \cdot (y_2 - y_1 + 1) \rfloor)$
\STATE \hspace{0.5cm} $ x_1, x_2\ \mathrel{+}= random( Uniform([-d_x, d_x]) ) $
\STATE \hspace{0.5cm} $ y_1, y_2 \ \mathrel{+}= random( Uniform([-d_y, d_y]) ) $
\STATE \hspace{0.5cm} \textbf{if} $x_1 > x_2$: \textbf{swap} $x_1, x_2$
\STATE \hspace{0.5cm} \textbf{if} $y_1 > y_2$: \textbf{swap} $y_1, y_2$
\STATE \hspace{0.5cm}\textbf{return} $Rectangle(int(x_1), int(y_1), int(x_2), int(y_2))$
\end{algorithmic}
\end{algorithm}

\begin{algorithm}[H]
\caption{Rectangle detection - genetic evolution}\label{alg:square}
\begin{algorithmic}
\STATE {\textsc{RandomRectangle}}$(M, w_{min}=30, h_{min}=30)$
\STATE \hspace{0.5cm}$N = \text{side\_length}(M)$
\STATE \hspace{0.5cm} \textbf{let} $ x_1 = random( Uniform([h_{min},\ N - w_{min}]) )$
\STATE \hspace{0.5cm} \textbf{let} $ x_2 = random( Uniform([x_1 + w_{min} - 1,\ N - 1]) )$
\STATE \hspace{0.5cm} \textbf{let} $ y_1 = random( Uniform([0,\ x_1 - h_{min}]) )$
\STATE \hspace{0.5cm} \textbf{let} $ y_2 = random( Uniform([y_1 + h_{min} - 1,\ x_1]) )$
\STATE \hspace{0.5cm} \textbf{return} $ Rectangle(x_1, y_1, x_2, y_2)$

\STATE {\textsc{Genetic}}$(M, n_{pop})$, $n_{pop} \in \mathbb{N}$
\STATE \hspace{0.5cm} \textbf{let} $ population = \emptyset $
\STATE \hspace{0.5cm} $ \textbf{while} \ \#population < n_{pop} $
\STATE \hspace{1.0cm} $population = population \cup RandomRectangle(M) $
\STATE \hspace{0.5cm} \textbf{let} $ pop_{fitness} = sorted\_ascending(population, Fitness) $
\STATE \hspace{0.5cm} \textbf{let} $ prev\_best = -\infty$
\STATE \hspace{0.5cm} $ \textbf{repeat} $
\STATE \hspace{1.0cm} //better half = top half (highest fitness)
\STATE \hspace{1.0cm} \textbf{let} $ parents = \text{top\_half}( pop_{fitness})$
\STATE \hspace{1.0cm} \textbf{let} $ elite = \text{top}(\max(2,\ \lfloor n_{pop}/20 \rfloor),\ pop_{fitness})$
\STATE \hspace{1.0cm} \textbf{let} $ population = elite $
\STATE \hspace{1.0cm} $ \textbf{while} \ \#population < n_{pop} $
\STATE \hspace{1.5cm} \textbf{let} $ p_1 = chooseRandom(parents) $
\STATE \hspace{1.5cm} \textbf{let} $ p_2 = chooseRandom(parents) $
\STATE \hspace{1.5cm} $population = population \cup Offspring(p_1,p_2) $
\STATE \hspace{1.0cm} \textbf{let} $ pop_{fitness} = sorted\_ascending(population, Fitness) $
\STATE \hspace{0.5cm} $ \textbf{until} \ best(pop_{fitness}) \leq prev\_best $
\STATE \hspace{0.5cm} \textbf{return} $best(pop_{fitness})$
\end{algorithmic}
\end{algorithm}

\section{Algorithms for cross detection}\label{sec:appendixB}

We modify the cross detection algorithm in~\cite{sionkowski2024application} to allow variable cross widths

\begin{algorithm}[H]
\caption{\textsc{Cross Detection}$(\vec{w}, k_{\min}, k_{\max}, $threshold$)$}
\begin{algorithmic}[1]
\STATE \textbf{Input:} 
$\vec{w}$ -- vector of column weights, 
$k_{\min}$ -- minimum radius, 
$k_{\max}$ -- maximum radius, 
threshold -- detection threshold
\STATE \textbf{Output:} List of detected crosses $(c, r)$ where $c$ is center, $r$ is radius
\vspace{0.5em}

\STATE $\textit{all\_scores} \leftarrow [] $
\FOR{$k = k_{\min}$ \textbf{to} $k_{\max} - 1$}
\STATE $\vec{w}_{SMA_k} \leftarrow \text{smooth}(\vec{w}, \text{window size } 2k+1)$
\STATE $\vec{z}_k \leftarrow \text{z-score normalize}(\vec{w}_{SMA_k})$
\STATE Append $\vec{z}_k$ to $\textit{all\_scores}$
\ENDFOR

\STATE $Z \leftarrow \text{stack}(\textit{all\_scores})$
\STATE $\vec{k}^* \leftarrow k_{\min} + \arg\max_k Z[k, i] \ \forall i$ \COMMENT{best radius per position}
\STATE $\vec{z}^* \leftarrow \max_k Z[k, i] \ \forall i$ \COMMENT{best score per position}

\vspace{0.3em}
\STATE $\textit{centers} \leftarrow \text{find\_local\_maxima}(\vec{z}^*, k_{\min},$ threshold$)$
\STATE $\textit{crosses} \leftarrow \{(c, \vec{k}^*_c) \mid c \in \textit{centers}\}$

\vspace{0.3em}
\COMMENT{--- Merge overlapping crosses ---}
\STATE $\textit{merged} \leftarrow emptyStack() $
\FOR{$(c, r)$ \textbf{in} crosses sorted by $c$}
\IF{$\textit{merged}$ is empty}
\STATE $\textit{merged.push((c,r))}$
\ELSE
\STATE $(c_{last}, r_{last}) \leftarrow \textit{merged.top()}$
\IF{$(c - r) \leq (c_{last} + r_{last})$}
\STATE $L \leftarrow \min(c_{last} - r_{last}, c - r)$
\STATE $R \leftarrow \max(c_{last} + r_{last}, c + r)$
\STATE $c' \leftarrow \lfloor (L + R) / 2 \rfloor$
\STATE $r' \leftarrow \lfloor (R - L) / 2 \rfloor$
\STATE $\textit{merged.pop()}$
\STATE $\textit{merged.push((c',r'))}$
\ELSE
\STATE $\textit{merged.push((c,r))}$
\ENDIF
\ENDIF
\ENDFOR

\vspace{0.3em}
\RETURN $\textit{merged}$
\end{algorithmic}
\end{algorithm}

\section{Scaling (Hurst) exponent}\label{sec:AppendixC}

We estimate the Hurst exponent using the following algorithm, see~\cite{ehrmann2015examination}.

\begin{algorithm}[H]
\caption{Hurst exponent (MSD method)}\label{alg:hurst}
\begin{algorithmic}
\STATE {\textsc{HurstMSD}}$(\textit{walk},\ \tau_{\min}=2,\ n_{\textit{lags}}=12)$
\STATE \textbf{Input:} $\textit{walk} = [(x_0,y_0),\ldots,(x_{L-1},y_{L-1})]$ -- random walk on $m_{i,i'} = 1$ points; $\tau_{\min}$ -- minimum lag; $n_{\textit{lags}}$ -- number of lag values
\STATE \textbf{Output:} Hurst exponent $H$ (float)
\vspace{0.25cm}
\STATE \hspace{0.5cm} \textbf{let} $L = |\textit{walk}|$; \textbf{if} $L < 32$: \textbf{return} NaN
\STATE \hspace{0.5cm} \textbf{let} $\tau_{\max} = \lfloor L/4 \rfloor$
\STATE \hspace{0.5cm} \textbf{let} $T = n_{\textit{lags}}$ integer lags log-spaced in $[\tau_{\min},\ \tau_{\max}]$
\STATE \hspace{0.5cm} \textbf{for} $\tau \in T$:
\STATE \hspace{1.0cm} \textbf{let} $\mathrm{MSD}(\tau) = \frac{1}{L-\tau}\sum_{t=0}^{L-\tau-1} \left\|(x_{t+\tau}-x_t,\ y_{t+\tau}-y_t)\right\|^2$
\STATE \hspace{0.5cm} \textbf{fit} linear regression: $\log \mathrm{MSD}(\tau) = \textit{slope} \cdot \log \tau + c$
\STATE \hspace{0.5cm} \textbf{return} $H = \textit{slope}\ /\ 2$ \hspace{0.5cm} // since $\mathrm{MSD}(\tau) \propto \tau^{2H}$
\end{algorithmic}
\end{algorithm}

\begin{algorithm}[H]
\caption{Hurst exponent (R/S method)}\label{alg:hurst_rs}
\begin{algorithmic}
\STATE {\textsc{HurstRS}}$(\textit{walk},\ s_{\min}=8,\ n_{\textit{scales}}=8)$
\STATE \textbf{Input:} $\textit{walk} = [(x_0,y_0),\ldots,(x_{L-1},y_{L-1})]$ -- random walk on $m_{i,i'} = 1$ points; $s_{\min}$ -- minimum segment size; $n_{\textit{scales}}$ -- number of scale values
\STATE \textbf{Output:} $\{H_x, H_y\}$ -- per-axis Hurst exponents (float or NaN)
\vspace{0.25cm}
\STATE \hspace{0.5cm} \textbf{if} $L < 32$: \textbf{return} $\{H_x\!:\!\mathrm{NaN},\ H_y\!:\!\mathrm{NaN}\}$
\STATE \hspace{0.5cm} \textbf{let} $(x_0,\ldots,x_{L-1})$ and $(y_0,\ldots,y_{L-1})$ be the coordinate sequences of \textit{walk}
\STATE \hspace{0.5cm} \textbf{return} $\{H_x\!:\!\textsc{HurstRS1D}(x,\ s_{\min},\ n_{\textit{scales}}),\ H_y\!:\!\textsc{HurstRS1D}(y,\ s_{\min},\ n_{\textit{scales}})\}$
\vspace{0.25cm}
\STATE {\textsc{HurstRS1D}}$(\xi,\ s_{\min},\ n_{\textit{scales}})$
\STATE \hspace{0.5cm} \textbf{let} $\Delta\xi_t = \xi_{t+1} - \xi_t$ for $t = 0,\ldots,L-2$ \hspace{0.5cm} // increments
\STATE \hspace{0.5cm} \textbf{let} $m = L - 1$; \textbf{if} $m < 16$: \textbf{return} NaN
\STATE \hspace{0.5cm} \textbf{let} $s_{\max} = \lfloor m/2 \rfloor$; \textbf{if} $s_{\max} < s_{\min}$: \textbf{return} NaN
\STATE \hspace{0.5cm} \textbf{let} $S = n_{\textit{scales}}$ distinct integer scales log-spaced in $[s_{\min},\ s_{\max}]$
\STATE \hspace{0.5cm} \textbf{let} $\mathit{RS\_vals} = []$, $\mathit{scale\_vals} = []$
\STATE \hspace{0.5cm} \textbf{for} $s \in S$ with $s \geq s_{\min}$ and $\lfloor m / s \rfloor \geq 2$:
\STATE \hspace{1.0cm} \textbf{let} $n_{seg} = \lfloor m / s \rfloor$; \textbf{let} $\mathit{RS\_seg} = []$
\STATE \hspace{1.0cm} \textbf{for} $k = 0,\ldots,n_{seg}-1$:
\STATE \hspace{1.5cm} \textbf{let} $\delta = \Delta\xi_{ks},\ldots,\Delta\xi_{(k+1)s-1}$ \hspace{0.5cm} // segment of increments
\STATE \hspace{1.5cm} \textbf{let} $\bar{\delta} = \frac{1}{s}\sum_{j=0}^{s-1}\delta_j$; \textbf{let} $Y_j = \sum_{u=0}^{j-1}(\delta_u - \bar{\delta})$ for $j=1,\ldots,s$ \hspace{0.5cm} // profile
\STATE \hspace{1.5cm} \textbf{let} $R = \max_j Y_j - \min_j Y_j$; \textbf{let} $\sigma = \sqrt{\frac{1}{s}\sum_{j=0}^{s-1}(\delta_j - \bar{\delta})^2}$
\STATE \hspace{1.5cm} \textbf{if} $\sigma > 0$: append $R/\sigma$ to $\mathit{RS\_seg}$
\STATE \hspace{1.0cm} \textbf{if} $\mathit{RS\_seg} \neq \emptyset$: append $\mathrm{mean}(\mathit{RS\_seg})$ to $\mathit{RS\_vals}$; append $s$ to $\mathit{scale\_vals}$
\STATE \hspace{0.5cm} \textbf{if} $|\mathit{RS\_vals}| < 2$: \textbf{return} NaN
\STATE \hspace{0.5cm} \textbf{fit} linear regression: $\log \mathit{RS\_vals} = H \cdot \log \mathit{scale\_vals} + c$
\STATE \hspace{0.5cm} \textbf{return} $H$ \hspace{0.5cm} // since $\mathbb{E}[R/S] \propto s^{H}$
\end{algorithmic}
\end{algorithm}

\begin{algorithm}[H]
\caption{Hurst exponent (theoretical method)}\label{alg:hurst_theoretical}
\begin{algorithmic}
\STATE
\STATE {\textsc{HurstTheoretical}}$(M,\ \mathit{start},\ n_0=1,\ n_{\max}=50,\ k=2)$
\STATE \textbf{Input:} $M$ -- recurrence plot ($N \times N$, $m_{i,i'} \in \{0,1\}$); $\mathit{start} = (s_x, s_y)$ -- starting point; $n_0$ -- first step for regression; $n_{\max}$ -- propagation steps; $k$ -- moment order
\STATE \textbf{Output:} Hurst exponent $H$ (float)
\vspace{0.25cm}
\STATE \hspace{0.5cm} \textbf{let} $\mathcal{S} = \{(x,y) : m_{y,x} = 1\}$ \hspace{0.5cm} // enumerate all $S$ $m_{i,i'} = 1$ points
\STATE \hspace{0.5cm} \textbf{if} $\mathit{start} \notin \mathcal{S}$: \textbf{return} NaN
\vspace{0.25cm}
\STATE \hspace{0.5cm} // Build column-stochastic transition matrix $P \in \mathbb{R}^{S \times S}$
\STATE \hspace{0.5cm} \textbf{for} each state $i \in \mathcal{S}$ with 4-connected recurrence neighbors $\mathcal{N}(i)$:
\STATE \hspace{1.0cm} \textbf{if} $|\mathcal{N}(i)| > 0$: $P_{j,i} = \frac{1}{|\mathcal{N}(i)|}$ for each $j \in \mathcal{N}(i)$
\STATE \hspace{1.0cm} \textbf{else}: $P_{i,i} = 1$ \hspace{0.5cm} // isolated point: we artificially introduce a self-loop to deal with such an unusual condition
\vspace{0.25cm}
\STATE \hspace{0.5cm} // Precompute $k$-th power of displacement norms from start
\STATE \hspace{0.5cm} \textbf{let} $d_j(k) = \left\|(x_j - s_x,\ y_j - s_y)\right\|^k$ for each state $j \in \mathcal{S}$
\vspace{0.25cm}
\STATE \hspace{0.5cm} // Propagate probability vector
\STATE \hspace{0.5cm} \textbf{fit line} \hspace{0.5cm} \textbf{let} $\mathbf{v} = \mathbf{e}_{\mathit{start}}$ \hspace{0.5cm} // delta distribution at starting point
\STATE \hspace{0.5cm} \textbf{for} $n = 1, 2, \ldots, n_{\max}$:
\STATE \hspace{1.0cm} $\mathbf{v} \leftarrow P\,\mathbf{v}$
\STATE \hspace{1.0cm} \textbf{if} $n \geq n_0$:
\STATE \hspace{1.5cm} \textbf{let} $m_k(n) = \mathbf{v} \cdot \mathbf{d} = \sum_{j \in \mathcal{S}} v_j \cdot d_j(k)$ \hspace{0.5cm} // $k$-th moment of displacement
\STATE \hspace{1.5cm} \textbf{if} $m_k(n) > 0$: record $(n,\ m_k(n))$
\vspace{0.25cm}
\STATE \hspace{0.5cm} \textbf{if} fewer regression: $\log m_k(n) = \mathit{slope} \cdot \log n + c$
\STATE \hspace{0.5cm} \textbf{return} $H = \mathit{slope}\ /\ k$ \hspace{0.5cm} // since $m_k(n) \propto n^{kH}$
\end{algorithmic}
\end{algorithm}

\end{document}